\documentclass[pdflatex,sn-mathphys-num]{sn-jnl}
\usepackage{quantikz}
\usepackage{physics}
\usepackage{tikz}
\usetikzlibrary{decorations.pathreplacing, calc,quantikz2}
\usepackage{subfig}
\usepackage{mathtools}
\usepackage{graphicx}%
\usepackage{multirow}%
\usepackage{amsmath,amssymb,amsfonts,amssymb}%
\usepackage{amsthm}%
\usepackage{mathrsfs}%
\usepackage[title]{appendix}%
\usepackage{xcolor}%
\usepackage{textcomp}%
\usepackage{manyfoot}%
\usepackage{booktabs}%
\usepackage{algorithm}%
\usepackage{algorithmicx}%
\usepackage{algpseudocode}%
\usepackage{listings}%

\DeclareMathOperator*{\argmin}{arg\,min}

\begin{document}

\title[Article Title]{Quantum Epistasis Model: Learning Higher-Order Protein Fitness Dependencies from Pairwise Quantum Interactions}
\author[1,2]{Muhammad Daud}
\author[3]{Cedric Damour}
\author[4]{Du Huynh}
\author*[1]{Jingbo Wang}\email{Jingbo.wang@uwa.edu.au}
\author*[2,5]{Frederic Cadet}\email{frederic.cadet.run@gmail.com}
\affil[1]{\orgdiv{QUISA}, \orgname{University of Western Australia}, \orgaddress{\city{Crawley}, \postcode{6009} \state{WA}, \country{Australia}}}
\affil[2]{\orgdiv{DSIMB, BIGR, Inserm}, \orgname{University Paris City \& University of Reunion}, \orgaddress{UMR \postcode{S1134}, \city{Paris}, \country{France}}}
\affil[3]{\orgdiv{ENERGYLab}, \orgname{University of Reunion}, \orgaddress{\city{Saint-Denis}, \postcode{EA 4079}, \country{France}}}
\affil[4]{\orgdiv{Department of Computing}, \orgname{University of Western Australia}, \orgaddress{\city{Crawley}, \postcode{6009} \state{WA}, \country{Australia}}}
\affil[5]{\orgdiv{Quantum for Biologics}, \orgname{PEACCEL}, \orgaddress{\city{Paris}, \country{France}}}

\abstract{Reconstructing protein fitness landscapes from limited experimental measurements is challenging due to the combinatorial growth of genotype space and the presence of higher-order epistatic interactions. Classical approaches based on Walsh expansions provide an established framework for modeling these dependencies, but explicitly incorporating higher-order interactions increases the number of candidate features. Here, we introduce the Quantum Epistasis Model (QEM), a supervised variational quantum framework that represents genotype-to-fitness relationships through the computational-basis probabilities of a quantum state. QEM combines a parameterized epistatic phase Hamiltonian with continuous-time quantum-walk evolution on the genotype hypercube, allowing nonlinear fitness dependencies to emerge from explicitly pairwise phase interactions. We employ progressive layerwise optimization to train the model and evaluate its predictive performance on the experimentally characterized mTagBFP2–mKate2 landscape, which comprises \(2^{13}=8192\) genotypes. QEM achieves a test \(R^2\) (Coefficient of determination) of 0.9384 using 106 variational parameters, outperforming pairwise Walsh regression and achieving accuracy comparable to third-order Walsh models. The nonlinear MoCHI benchmark achieves higher predictive accuracy with a larger parameterization in the investigated pairwise configuration. Progressive layerwise optimization achieves approximately 26-fold lower training mean squared error than direct full-circuit optimization at circuit depth $L=15$ in the investigated comparison. Walsh spectral analysis reveals that the learned fitness representation contains higher-order components despite the pairwise phase Hamiltonian. Removing these components increases test RMSE by 43.7\%, demonstrating their contribution to prediction accuracy. These findings establish QEM as a structured quantum approach to epistatic fitness landscape prediction, highlighting its ability to generate useful higher-order dependencies without explicitly parameterizing higher-order phase interactions.}

\maketitle

\section{Introduction}
Understanding the relationship between genetic variation and protein function is a fundamental challenge in molecular biology and protein engineering~\cite{RomeroArnold2009}. This relationship is complicated by epistasis, whereby the phenotypic effect of a mutation depends on the genetic background in which it occurs. Such dependencies may involve multiple mutation positions, giving rise to higher-order interactions and complex fitness landscapes~\cite{Zhou2020}. For a protein with \(k\) binary mutation positions, the corresponding landscape contains \(2^k\) possible genotypes. Although high-throughput experimental techniques have enabled increasingly comprehensive measurements of mutational effects, exhaustive characterization becomes impractical as the number of positions increases~\cite{Fowler2014}. Reconstructing fitness landscapes from incomplete experimental observations therefore remains an important computational problem.

A well-established framework for describing epistasis is the Walsh-Hadamard representation of binary genotype landscapes. Poelwijk et al.~\cite{Poelwijk2016} established the mathematical relationships between different epistatic representations and Walsh-Hadamard transformations, enabling the decomposition of genotype-phenotype relationships into contributions associated with different interaction orders. This framework has been applied to experimentally characterized protein landscapes, including the mTagBFP2–mKate2 fluorescent protein system investigated by their group~\cite{Poelwijk2019}, comprising all \(2^{13}=8192\) combinations of 13 binary mutation positions. Their analysis revealed higher-order epistatic contributions alongside substantial sparsity in the interaction structure. Related developments in Walsh-based reconstruction and sparse regression have further demonstrated the usefulness of these representations for analyzing incomplete genotype-phenotype data~\cite{Faure2024}.

Despite their interpretability, explicit epistatic representations face a combinatorial growth in the number of candidate interactions~\cite{Faure2024}. For a binary genotype space with $k$ mutation positions, the number of candidate interaction terms up to order $r_{\max}$, including the constant term, is
\begin{equation}
    N_{\mathrm{int}}(k,r_{\max})= \sum_{r=0}^{r_{\max}}\binom{k}{r},
    \label{eq:interaction_count}
\end{equation}
which reaches $2^k$ when all interaction orders are included. Classical methods such as ordinary least squares (OLS) and least absolute shrinkage and selection operator (LASSO) regression estimate these contributions directly, with LASSO promoting sparse coefficient representations. While low-order truncation and regularization can reduce computational demands, representing increasingly complex higher-order dependencies may require larger interaction dictionaries. Although nonlinear classical models provide alternative representations, this combinatorial structure motivates investigating approaches that can generate higher-order dependencies without independently parameterizing every possible interaction~\cite{Chen2023,Biswas2021}.

Parameterized quantum circuits offer one such possibility by representing probability distributions through quantum-state amplitudes and interference. Quantum circuit Born machines provide a well-established framework for learning probabilistic distributions from measurements in the computational basis~\cite{LiuWang2018,epait2022}. In particular, Ising Born machines employ parameterized diagonal interactions and non-commuting mixing operations to generate expressive distributions~\cite{Coyle2020}. These constructions motivate investigating whether alternating mutation-dependent phase interactions and quantum-walk dynamics can provide a compact parameterization of protein fitness landscapes. The nonlinear dependence of measurement probabilities on circuit parameters motivates investigating whether higher-order fitness dependencies can emerge from a phase Hamiltonian restricted to pairwise interactions. Whether such representations offer computational advantages over classical approaches remains an open question.

In this work, we introduce Quantum Epistasis Model (QEM), a supervised variational quantum framework for protein fitness landscape prediction. Each genotype is represented by a computational-basis state, and a uniform superposition initializes the complete binary genotype space. The ansatz alternates evolution under an epistatic phase Hamiltonian with continuous-time quantum-walk dynamics on the hypercube. The phase Hamiltonian contains independently trainable single-site and pairwise interactions, shared across circuit layers, while the walk evolution introduces additional variational parameters. Experimental fitness measurements supervise the resulting probability distribution through a reference-normalized regression objective. Consequently, QEM generates a global fitness representation without explicitly introducing independent parameters for higher-order phase interactions.

We investigate QEM using the mTagBFP2–mKate2 landscape, examining predictive generalization under limited training-data availability and the effectiveness of progressive layerwise optimization, motivated by established variational-circuit training strategies~\cite{Skolik2021}. We compare its predictive accuracy with classical Walsh OLS and LASSO regression across multiple interaction orders. Finally, Walsh spectral analysis is used to determine whether higher-order dependencies emerge in QEM predictions and contribute to held-out predictive accuracy. Together, these investigations examine the representational capabilities and trainability of a structured quantum approach to learning epistatic fitness landscapes.

\section{Theoretical Foundations}

\subsection{Genotype Space as Hypercube Graph}
\label{prob struc}
We model the genotype space for a protein as the Hamming graph with alphabet size $n=2$, i.e., $H(k,2)$, equivalent to a $k$-dimensional Hypercube graph, $Q_k$~\cite{Daud2025}. Each genotype $\mathbf{x}=(x_{k-1},x_{k-2},\dots,x_0)$ is mapped to a node $v\in V$ on the hypercube, and its neighborhood is defined by the existence of an edge $e_{\mathbf{x},\mathbf{y}}$ between any two genotypes that differ by Hamming distance $d_H(\mathbf{x},\mathbf{y})=1$. The graph structure $Q_k=(V,E)$ is embedded as,
\begin{equation}
    \label{hypercube_map}
    V=\{0,1\}^{k}, \qquad  E=\{\{\mathbf{x},\mathbf{y}\}\subseteq V:d_H(\mathbf{x},\mathbf{y})=1\},
\end{equation}
where $V$ and $E$ are sets of nodes and edges, respectively. The fitness landscape is then represented as a graph signal that assigns a real-valued phenotype to each genotype over $Q_k$,

\begin{equation}
\label{fitness_map}
f=(f_{\mathbf{x}_0},f_{\mathbf{x}_1},\dots,f_{\mathbf{x}_{N-1}})\in \mathbb{R}^N\quad\text{with}\quad N=2^k,
\end{equation}
where each component $f_\mathbf{x}$ denotes the fitness associated with the genotype represented by vertex $\mathbf{x}\in V$. In practice, fitness is measured only on a subset of vertices $\mathcal{K}\subset V$, while the unobserved set $M=V\setminus \mathcal{K}$ must be inferred from the observed signal on $\mathcal{K}$ together with the hypercube graph structure of $Q_k$.

\subsection{Initialization of the Genotype Hypercube}
\label{enc}

Considering a fitness landscape defined over \(k\) binary mutation sites, each genotype is represented by a bit string \(\mathbf{x}=(x_{k-1},x_{k-2},\ldots,x_0)\in\{0,1\}^k,\) where \(x_i=0\) and \(x_i=1\) denote the two possible amino-acid states at site \(i\). Each mutation site is therefore mapped to one qubit, so that the computational basis state \(\ket{\mathbf{x}}=\ket{x_{k-1}x_{k-2}\cdots x_0}\) represents one genotype. A $k$-qubit register therefore encodes the vertices of the genotype hypercube in its computational basis. The initial quantum state is constructed as an equal superposition over all $2^k$ genotypes,
\begin{equation}
\ket{\Psi_\text{initial}}=H^{\otimes k}\ket{0}^{\otimes k}=
\frac{1}{\sqrt{2^k}}
\sum_{\mathbf{x}\in\{0,1\}^k}\ket{\mathbf{x}}.
\label{eq}
\end{equation}
Every genotype initially has a uniform probability \(p(\mathbf{x})=2^{-k}\)~\cite{Coyle2020}. Consequently, any non-uniform probabilities in the final measurement distribution are generated by the trainable phase and walk operations of the ansatz rather than being directly encoded into the initial amplitudes.

\subsection{Variational Hamiltonian Ansatz}
\label{model}
We formulate the Quantum Epistasis Model (QEM) as a supervised variational quantum model for learning the genotype-to-fitness mapping from experimental measurements. Rather than encoding each genotype through an input-dependent quantum circuit, QEM constructs a global quantum-state representation over the genotype space, where each computational-basis state corresponds to a distinct genotype~\cite{Coyle2020}. The objective is to learn a parameterized probability distribution that can be mapped to experimentally observed fitness values.

Starting from the uniform superposition \(\ket{\Psi_{\text{initial}}}\), the QEM ansatz consists of \(L\) alternating applications of a diagonal phase operator \(U_{\mathrm{phase}}\) and a quantum-walk operator \(U_{\mathrm{walk}}\)~\cite{Hadfield2019}. The final state is
\begin{equation}
\label{varQ}
\ket{\Psi_{\text{final}}(\boldsymbol{\Theta})}=U_L U_{L-1}\cdots U_1\ket{\Psi_{\text{initial}}},\qquad U_\ell = U_{\mathrm{walk}}(t_\ell)U_{\mathrm{phase}}(\boldsymbol{\theta}).
\end{equation}
Here, \(\boldsymbol{\Theta}=(\boldsymbol{\theta},t_1,\ldots,t_L)\) denotes the complete set of variational parameters. The coefficients \(\boldsymbol{\theta}=\{\theta_S\}\) are shared across all layers and determine the genotype-dependent phase interactions, whereas \(t_\ell\) independently controls the quantum-walk evolution in layer \(\ell\).

The two operators perform complementary transformations.
The phase operator introduces relative phases determined
by mutation configurations, while the quantum walk couples computational-basis states corresponding to genotypes connected by single mutations. Their alternating, generally non-commuting action produces interference patterns that determine the final measurement probabilities~\cite{Farhi2014}.

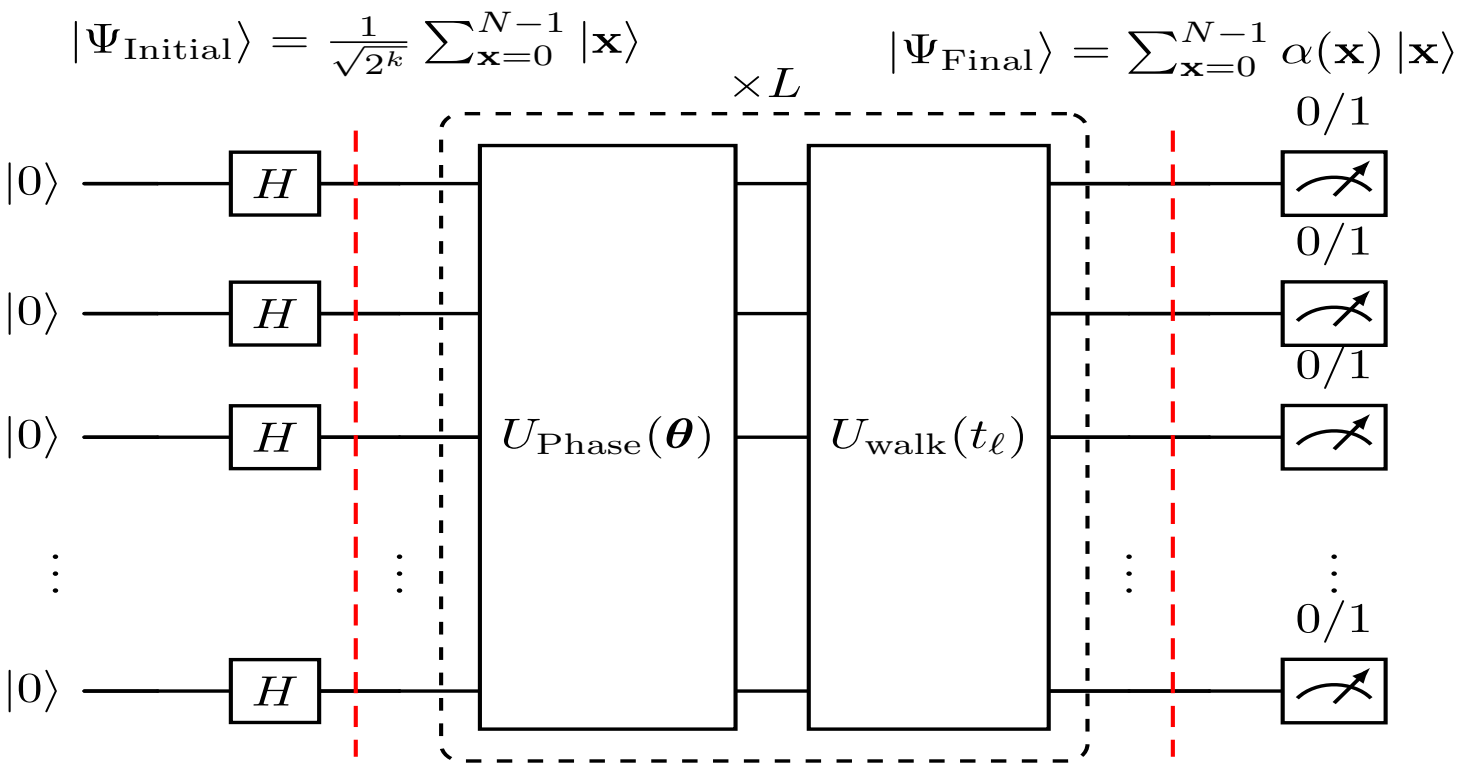
\begin{figure}[h]
    \centering
    \resizebox{10cm}{3cm}{
    \begin{quantikz}[column sep=0.5cm]
        \lstick{$\ket{0}$} & \qw & \gate{H}\slice[label style={yshift=0.3cm}]{$\ket{\Psi_\mathrm{Initial}}=\frac{1}{\sqrt{2^k}}\sum_{\mathbf{x}=0}^{N-1}\ket{\mathbf{x}}$}&\qw & \gate[5]{U_\mathrm{Phase}(\boldsymbol{\theta})}\gategroup[5,steps=2, style={dashed,rounded corners}]{$\times L$}&\gate[5]{U_\mathrm{walk}(t_\ell)} & \qw\slice[label style={yshift=0.3cm}]{$\ket{\Psi_\mathrm{Final}}=\sum_{\mathbf{x}=0}^{N-1}\alpha(\mathbf{x})\ket{\mathbf{x}}$} & \qw & \meter{0/1}\\
        \lstick{$\ket{0}$} & \qw & \gate{H} &\qw& & & \qw & \qw &\meter{0/1} \\
        \lstick{$\ket{0}$} & \qw & \gate{H} &\qw &\qw &  & \qw & \qw &\meter{0/1} \\
        \lstick{\vdots} & \wireoverride{t}& \wireoverride{t} & \wireoverride{t}\vdots & \wireoverride{t} & \wireoverride{t} & \wireoverride{t}\vdots & \wireoverride{t} &\wireoverride{t}\vdots\\
        \lstick{$\ket{0}$} & \qw & \gate{H} &\qw& & & \qw & \qw &\meter{0/1}
    \end{quantikz}}
    \caption{
    Schematic representation of the Quantum Epistasis
    Model (QEM). An initial uniform superposition
    represents the binary genotype space. The variational
    circuit consists of $L$ alternating epistatic phase
    and quantum-walk layers, with phase parameters
    shared across layers and independently trainable
    walk times. Computational-basis measurements
    produce genotype probabilities, which are calibrated
    to obtain fitness predictions. Experimental
    fitness measurements supervise the optimization
    of the circuit parameters.
    }
    \label{fig:qem_circuit}
\end{figure}
\subsubsection{Quantum-walk evolution}

The genotype space associated with \(k\) binary mutation positions forms a \(k\)-dimensional hypercube \(Q_k=(V,E)\). Each vertex represents a genotype \(\mathbf{x}\in\{0,1\}^k\), and two vertices are adjacent when their genotypes differ at exactly one mutation position. The adjacency matrix of the hypercube can be expressed using Pauli-\(X\) operators as
\begin{equation}
\label{hypercube adj}
A=\sum_{q=0}^{k-1}X_q,\qquad X_q=\mathbb{I}^{\otimes(k-q-1)}\otimes X\otimes\mathbb{I}^{\otimes q}.
\end{equation}
We define the walk operator through continuous-time quantum evolution generated by this adjacency matrix,
\begin{equation}
\label{unit_walk}
U_{\mathrm{walk}}(t_\ell)=e^{-\mathrm{i}t_\ell A}=\prod_{q=0}^{k-1}e^{-\mathrm{i}t_\ell X_q}.
\end{equation}
Because the individual Pauli-$X$ operators commute, the walk unitary decomposes exactly into single-qubit rotations \(R_X(2t_\ell)\)~\cite{Farhi2014}. The evolution coherently couples genotypes according to their Hamming distance, thereby allowing amplitudes associated with different mutation configurations to interfere. The variational walk times control this evolution and determine how the phase information introduced by the diagonal operator is transformed into the final probability distribution~\cite{Marsh2020}.

\subsubsection{Epistatic Phase Evolution}
To introduce mutation-dependent structure into the quantum evolution, we construct a diagonal Hamiltonian from the products of Pauli-$Z$ operators. Inspired by Ising-type interaction Hamiltonians~\cite{Havlicek2019}, the phase generator is defined as
\begin{equation}
\label{spin_hamiltonian}
H_{\mathrm{epi}}(\boldsymbol{\theta})=\sum_{i=0}^{k-1}\theta_i Z_i+\sum_{i<j}\theta_{ij}Z_iZ_j+\sum_{i<j<m}\theta_{ijm}Z_iZ_jZ_m+\cdots=\sum_{\substack{S\subseteq\{0,\ldots,k-1\}\\1\leq |S|\leq r_\mathrm{max}}}\theta_S Z_S,
\end{equation}

where $Z_S=\prod_{q\in S}Z_q$ and $r_{\max}$ denotes the maximum interaction order explicitly included in the Hamiltonian. Each independently trainable coefficient $\theta_S$ controls the phase contribution associated with a particular subset of mutation positions~\cite{Sailer2017}. Single-site, pairwise, and higher-order terms describe joint phase contributions involving one, two, or multiple mutation positions, respectively. In this study, we primarily consider $r_{\max}=2$.

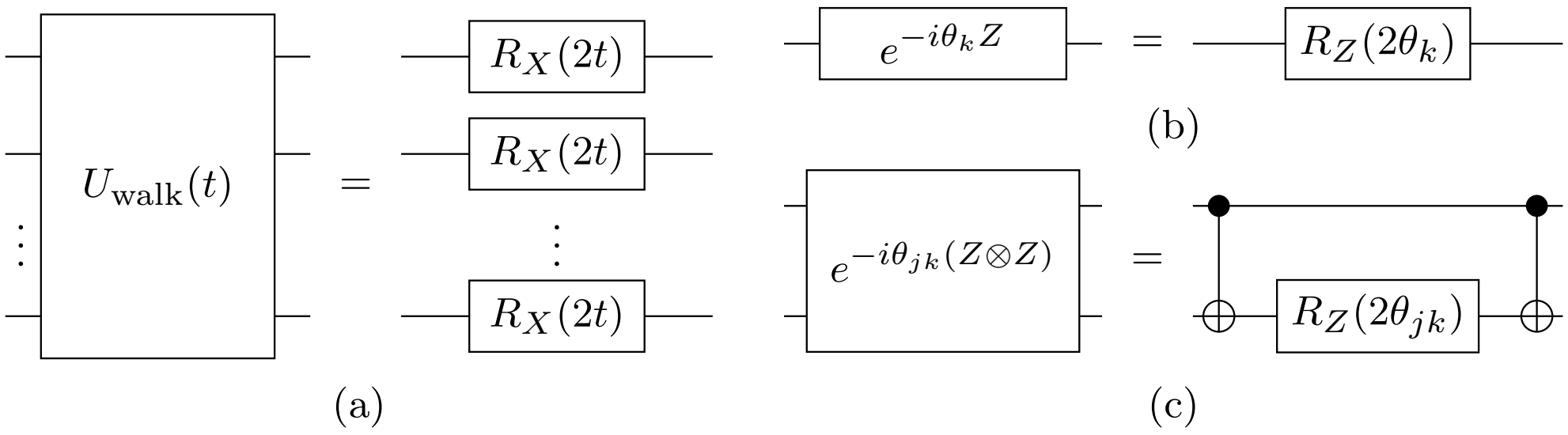
\begin{figure}[htbp]
\centering
\resizebox{\linewidth}{!}{%
\begin{tikzpicture}[
    font=\small,
    gate/.style={
        draw,
        fill=white,
        minimum height=0.55cm,
        minimum width=1.35cm,
        inner sep=3pt
    },
    operator/.style={
        draw,
        fill=white,
        minimum width=1.8cm,
        inner sep=4pt
    },
    wire/.style={line width=0.4pt},
    control/.style={
        circle,
        fill=black,
        inner sep=1.7pt
    }
]


\begin{scope}

    \foreach \y in {-0.35,-1.10,-2.35} {

        \draw[wire] (0,\y) -- (2.35,\y);
        \draw[wire] (3.05,\y) -- (5.45,\y);

        \node[gate] at (4.25,\y)
            {$R_X(2t)$};
    }

    \node[operator,minimum height=2.65cm]
        at (1.175,-1.35)
        {$U_{\mathrm{walk}}(t)$};

    \node at (2.70,-1.35) {$=$};

    \node at (0.12,-1.70) {$\vdots$};
    \node at (4.25,-1.70) {$\vdots$};

    \node at (2.725,-3.05) {(a)};

\end{scope}


\begin{scope}[xshift=6.0cm,yshift=-0.25cm]

    \draw[wire] (0,0) -- (2.45,0);

    \node[gate,minimum width=1.9cm]
        at (1.225,0)
        {$e^{-i\theta_k Z}$};

    \node at (2.80,0) {$=$};

    \draw[wire] (3.15,0) -- (6.0,0);

    \node[gate] at (4.575,0)
        {$R_Z(2\theta_k)$};

    \node at (3.0,-0.65) {(b)};

\end{scope}


\begin{scope}[xshift=6.0cm,yshift=-1.50cm]

    \draw[wire] (0,0) -- (2.45,0);
    \draw[wire] (0,-0.85) -- (2.45,-0.85);

    \node[
        operator,
        minimum width=2.1cm,
        minimum height=1.40cm
    ] at (1.225,-0.425)
        {$e^{-i\theta_{jk}(Z\otimes Z)}$};

    \node at (2.80,-0.425) {$=$};

    \draw[wire] (3.15,0) -- (6.0,0);
    \draw[wire] (3.15,-0.85) -- (6.0,-0.85);

    \foreach \x in {3.35,5.80} {

        \draw[wire] (\x,0) -- (\x,-0.85);

        \node[control] at (\x,0) {};

        \draw[fill=white]
            (\x,-0.85) circle (0.12);

        \draw
            ({\x-0.12},-0.85)
            --
            ({\x+0.12},-0.85);

        \draw
            (\x,-0.97)
            --
            (\x,-0.73);
    }

    \node[gate] at (4.575,-0.85)
        {$R_Z(2\theta_{jk})$};

    \node at (3.0,-1.55) {(c)};

\end{scope}

\end{tikzpicture}%
}
\caption{Elementary gate decompositions of the Hamiltonian-generated operators employed in QEM. (a) The hypercube quantum-walk operator decomposes into single-qubit $R_X$ rotations. (b) A single-site phase interaction is implemented through an $R_Z$ rotation. (c) A pairwise phase interaction is implemented through two CNOT gates and an $R_Z$ rotation. These operator decompositions apply to arbitrary quantum states.}

\label{fig:qem_gates}
\end{figure}

The computational-basis states are eigenstates
of the diagonal Hamiltonian, satisfying
\begin{equation}
H_{\mathrm{epi}}(\boldsymbol{\theta})
\ket{\mathbf{x}}=h_{r_\mathrm{max}}(\mathbf{x},\boldsymbol{\theta}) \ket{\mathbf{x}},\quad\text{where}\quad h_{r_\mathrm{max}}(\mathbf{x},\boldsymbol{\theta}) = \sum_{\substack{S\subseteq\{0,\ldots,k-1\}\\ 1\leq |S|\leq r_\mathrm{max}}}\theta_S\chi_S(\mathbf{x}).
\end{equation}
The functions \(\chi_S(\mathbf{x}) =(-1)^{\sum_{q\in S}x_q}\) are Walsh characters on the binary genotype space. Consequently, the interaction order $r_\mathrm{max}$ provides an explicit connection between the locality of the phase Hamiltonian and the interaction structure commonly used to describe epistatic fitness landscapes. The corresponding phase operator, and its action on a genotype is given as
\begin{equation}
\label{phase_unit}
U_{\mathrm{phase}}(\boldsymbol{\theta}) = e^{-\mathrm{i} H_{\mathrm{epi}}(\boldsymbol{\theta})},\qquad U_{\mathrm{phase}}(\boldsymbol{\theta}) \ket{\mathbf{x}} = e^{-\mathrm{i} h_{r_\mathrm{max}}(\mathbf{x},\boldsymbol{\theta})} \ket{\mathbf{x}}.
\end{equation}
The phase Hamiltonian does not directly encode the experimental fitness values. Instead, its coefficients are learned through supervised optimization~\cite{Mitarai2018}. The number of independent phase coefficients included up to interaction order $r_\mathrm{max}$ is \(N_{\boldsymbol{\theta}}(r_\mathrm{max})=\sum_{r=1}^{r_\mathrm{max}}\binom{k}{r}\). Furthermore, restricting the phase generator to interaction order $r_\mathrm{max}$ does not impose the same strict restriction on the final probability distribution, which is obtained through phase evolution, quantum interference and nonlinear probability readout. The elementary gate decompositions of the walk
and phase operators are illustrated in
Fig.~\ref{fig:qem_gates}.

\subsubsection{Fitness prediction from quantum probabilities}

The alternating evolution produces a final quantum state \(\ket{\Psi(\boldsymbol{\Theta})}=\sum_{\mathbf{x}\in\{0,1\}^k}\alpha_{\boldsymbol{\Theta}}(\mathbf{x})\ket{\mathbf{x}},
\) where the computational-basis probability associated
with genotype \(\mathbf{x}\) is given by the expectation of the genotype projector operator \(P_\mathbf{x}=\ketbra{\mathbf{x}}{\mathbf{x}}\)~\cite{LiuWang2018},

\begin{equation}
\label{qem_probability}
p_{\boldsymbol{\Theta}}(\mathbf{x})
=\langle P_\mathbf{x}\rangle=
\left|
\braket{\mathbf{x}}
{\Psi(\boldsymbol{\Theta})}
\right|^2.
\end{equation}
To obtain a numerical fitness estimate, we define
the predicted fitness relative to a reference
genotype $\mathbf{x}_{\mathrm{ref}}$ as
\begin{equation}
\label{qem_fitness}
\hat{f}_{\boldsymbol{\Theta}}(\mathbf{x})=f(\mathbf{x}_{\mathrm{ref}})\frac{\langle P_\mathbf{x}\rangle}{\langle P_{\mathbf{x}_\mathrm{ref}}\rangle}.
\end{equation}
This reference normalization fixes the predicted fitness scale using the experimentally measured reference fitness, without introducing an independently trainable output-scale parameter. With the phase parameters shared across layers, the total number of trainable parameters is \(N_{\mathrm{param}}=N_{\boldsymbol{\theta}}(r_\mathrm{max})+L\). The interaction order \(r_\mathrm{max}\) determines the number of independently parameterized mutation interactions \(N_{\boldsymbol{\theta}}(r_\mathrm{max})\), while the circuit depth \(L\) controls the number of alternating phase--walk evolutions.

The parameters $\boldsymbol{\Theta}$ are optimized using experimentally measured genotype--fitness pairs so that the predicted fitness values reproduce the observed landscape. Once trained, the same parameterized quantum state defines predictions for genotypes not included in the training set. The resulting fitness representation is therefore not obtained by evaluating the diagonal Hamiltonian directly. Instead, it emerges from the interference generated by alternating mutation-dependent phase evolution and quantum-walk dynamics. The probability-based readout restricts the present formulation to nonnegative fitness
representations.

\subsection{Supervised Learning Objective and Layer-wise Optimization}
The QEM parameters are learned by minimizing the discrepancy between experimentally measured fitness values and predictions obtained from the computational-basis probabilities of the variational quantum state. Let \(\mathcal{T}\subseteq\{0,1\}^k\) denote the set of genotypes available for training, and let \(\mathbf{x}_{\mathrm{ref}}\in\mathcal{T}\) be a reference genotype with positive experimental fitness. We define the experimental relative fitness and its QEM prediction as

\begin{equation}\label{readout}
g(\mathbf{x})=
\frac{f(\mathbf{x})}{f(\mathbf{x}_{\mathrm{ref}})},
\qquad
\hat{g}_{\boldsymbol{\Theta}}(\mathbf{x})=
\frac{\langle P_\mathbf{x}\rangle}
{\langle P_{\mathbf{x}_{\mathrm{ref}}}\rangle}.
\end{equation}
The normalization by a common reference genotype eliminates the need to assign an independently trainable output scale to the model. We train QEM using the mean squared error (MSE) between the experimental and predicted relative fitness values,

\begin{equation}
\mathcal{L}_{\mathrm{MSE}}(\boldsymbol{\Theta})
=
\frac{1}{|\mathcal{T}|}
\sum_{\mathbf{x}\in\mathcal{T}}
\left(
\hat{g}_{\boldsymbol{\Theta}}(\mathbf{x})-g(\mathbf{x})
\right)^2.
\end{equation}

This objective directly evaluates the ability of the variational quantum state to reproduce the observed relative-fitness landscape~\cite{Mitarai2018}. Only the training genotypes contribute to the optimization objective, while the unobserved or held-out genotypes remain available for evaluating predictive generalization. The probability associated with the reference genotype is required to remain nonzero.

\subsubsection{Layer-wise Learning}\label{LWL}
The optimization of parameterized quantum circuits becomes increasingly challenging as circuit depth and parameter count grow. In particular, variational quantum circuits may exhibit barren plateaus, characterized by concentration of gradients around zero, making the identification of useful parameter updates difficult~\cite{Cerezo2021,McClean2018}. The occurrence of such behaviour depends on the circuit architecture, parameter initialization and objective function~\cite{Grant2019}. To improve the trainability of QEM, we employ a progressive layerwise optimization strategy motivated by established layerwise learning methods for variational quantum circuits~\cite{Skolik2021,Bilkis2023}. Rather than initializing and optimizing a circuit at the maximum prescribed depth, the ansatz is constructed incrementally, using the optimized parameters of the preceding depth to initialize the next. 

At depth $d$, the QEM state is
\begin{equation}
    |\Psi_d(\boldsymbol{\Theta}_d)\rangle = U_d\cdots U_1|\Psi_{\mathrm{initial}}\rangle,
\end{equation}
where $\boldsymbol{\Theta}_d =(\boldsymbol{\theta},t_1,\ldots,t_d)$. The phase coefficients \(\boldsymbol{\theta}\) are shared across all layers, while each additional layer introduces one independent walk-time parameter. Consequently, the number of trainable parameters grows according to \(N_{\mathrm{param}}(d)=N_{\boldsymbol{\theta}}(r_\mathrm{max})+d\). Training begins with a single layer, for which all phase coefficients and the first walk time are jointly optimized from a small random initialization. Once the depth-\((d-1)\) model has been optimized, a new phase-walk layer is appended, with the newly introduced walk time initialized to zero, \(\boldsymbol{\Theta}_d=(\boldsymbol{\Theta}_{d-1}^{*},t_d=0)\). An important property of this initialization follows from \(U_{\mathrm{walk}}(0)=\mathbb{I}\). Because the final added operation is then diagonal in the computational basis, \(\ket{\Psi_d(\boldsymbol{\Theta}_d)}=U_{\mathrm{phase}}(\boldsymbol{\theta}^{})
\ket{\Psi_{d-1}(\boldsymbol{\Theta}_{d-1})}
\). Although the quantum state acquires additional phases, its computational-basis probabilities remain unchanged, \(p_{\boldsymbol{\Theta}_{d-1}^{*}}(\mathbf{x})\). Therefore, extending the circuit does not perturb the previously learned fitness predictions at initialization, and the initial training objective at depth \(d\) equals that of the optimized depth-\((d-1)\) model.

Each subsequent depth is optimized in two stages. First, only the newly introduced walk time \(t_d\) is varied, while all previously learned parameters are held fixed. This stage explores the additional walk dynamics without modifying the existing phase-interaction structure. Second, all parameters \((\boldsymbol{\theta},t_1,\ldots,t_d)\) are jointly refined to improve the fitness reconstruction. At both stages, the previously obtained parameter vector is retained as a fallback whenever the optimizer fails to identify a lower training objective. Thus, the accepted solutions satisfy
\begin{equation}\label{LWL_eq}
\mathcal{L}_{\mathrm{MSE}}(\boldsymbol{\Theta}_d^{*})\leq \mathcal{L}_{\mathrm{MSE}}(\boldsymbol{\Theta}_{d-1}^{*}).
\end{equation}
This non-increasing training loss follows from the probability-preserving initialization and the acceptance procedure. It does not imply monotonic improvement in generalization.

Layerwise optimization provides a structured alternative to training a fully initialized deep circuit. By beginning with a shallow ansatz and progressively expanding its depth, the optimization remains close to previously learned parameter configurations instead of repeatedly exploring independently randomized deep circuits. Such strategies have been investigated as a means of improving variational-circuit trainability and reducing susceptibility to barren plateaus~\cite{Skolik2021}. Nevertheless, the present approach does not establish the absence of barren plateaus in QEM. In particular, the fitness objective depends on computational-basis probabilities and their ratios, and existing trainability guarantees for specific local observables do not directly apply. We therefore regard progressive optimization as a practical training strategy rather than a theoretical guarantee against exponentially vanishing gradients.
\subsubsection{Model Selection}
At each depth, the optimized QEM is evaluated on a separate validation set \(\mathcal{V}\), which is excluded from parameter optimization. The final circuit depth is selected according to
\begin{equation}\label{model_sel}
    d^*=\argmin_{1\leq d\leq L}\frac{1}{|\mathcal{V}|}\sum_{\mathbf{x}\in\mathcal{V}}\left(\hat{g}_{\boldsymbol{\Theta}^*_d}(\mathbf{x})-g(\mathbf{x})\right)^2.
\end{equation}
The selected model is subsequently evaluated on an independent test set to assess its ability to predict fitness for genotypes not used during training or model selection. All training experiments considered here employ exact state vector probabilities. Consequently, the reported optimization behaviour does not include the effects of finite-shot measurement noise or hardware errors, which could introduce additional challenges for the practical trainability of the model.

\section{Results}
We evaluate the Quantum Epistasis Model (QEM) on the experimentally characterized mTagBFP2–mKate2 fitness landscape reported by Poelwijk et al.~\cite{Poelwijk2019}, comprising 13 binary mutation positions and \(2^{13}=8192\) possible genotypes. The complete landscape enables controlled investigations of fitness prediction from limited experimental measurements. Our experiments examine two aspects of QEM: predictive generalization under varying training-data availability and the effectiveness of progressive layerwise optimization. Throughout the paper, we use a phase Hamiltonian containing single-site and pairwise interactions, with phase coefficients shared across layers. The model is trained using mean squared error (MSE) on relative fitness, with probabilities obtained through exact state vector simulation.
\subsection{Experimental Setup}\label{Setup}
The modeled phenotype corresponds to the combined
brightness of the mTagBFP2--mKate2 fluorescent-protein
landscape reported by Poelwijk et al.~\cite{Poelwijk2019}.
The measured phenotype values $f(\mathbf{x})$ are
normalized with respect to the reference genotype
according to Eq.~(\ref{readout}). We use the reference
genotype $\mathbf{x}_{\mathrm{ref}}=(0,\ldots,0)
\in\{0,1\}^{13}$, with measured fitness
$f(\mathbf{x}_{\mathrm{ref}})\approx 1.58$.
The reference genotype is retained in every training
subset to maintain a consistent relative-fitness scale.

To investigate the influence of limited experimental observations, we train QEM using 5\%, 10\%, 30\%, 50\%, and 70\% of the complete genotype space. We establish a common mutation-order-stratified partition consisting of approximately 70\% (5734 genotypes) training, 20\% (1636 genotypes) validation, and 10\% (822 genotypes) testing data. Smaller training sets are constructed as nested subsets of the training partition, while validation and test sets remain fixed. For each training fraction, QEM is optimized using progressive layerwise learning, with circuit depth selected according to validation MSE. Predictive performance is evaluated on the common test set using root mean squared error (RMSE) and the coefficient of determination \((R^2)\). This investigation quantifies how decreasing experimental data availability affects the model's ability to reconstruct unobserved fitness values.

We further compare progressive layerwise learning with direct optimization of the complete QEM circuit. In the direct approach, all phase coefficients and walk times of a fixed-depth circuit \((L)\) are initialized and optimized jointly. In contrast, layerwise learning progressively increases circuit depth, using the optimized parameters from preceding layers for initialization. Both approaches employ identical circuit architectures, training partitions, loss functions, and classical optimizers. Optimization performance is assessed through training and validation errors, convergence behaviour, and cumulative objective-function evaluations under comparable computational budgets. This comparison investigates whether progressive circuit construction improves the trainability and predictive generalization of QEM relative to direct full-depth optimization, without presupposing the absence of barren plateaus.

\subsection{Effect of Experimental Data Availability on Fitness Prediction}
To investigate the influence of limited experimental observations, QEM was trained using 5\%, 10\%, 30\%, 50\%, and 70\% of the mTagBFP2–mKate2 fitness landscape. 
\begin{figure}[h]
    \centering
    \includegraphics[width=0.6\linewidth]{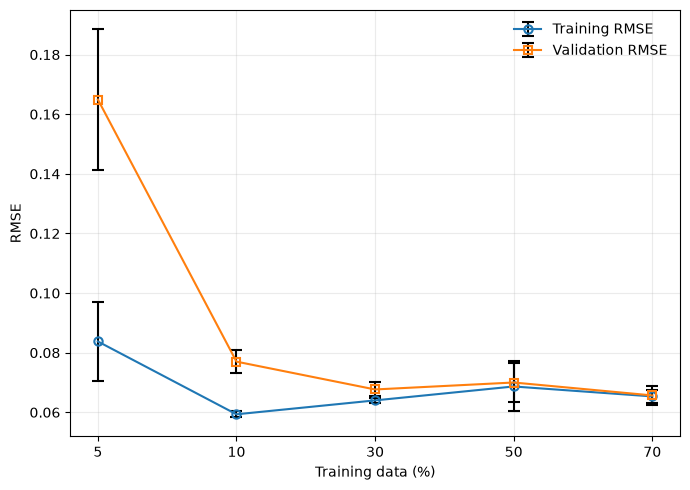}
    \caption{Mean training and validation root mean squared error (RMSE) across multiple seeds for training fractions of 5\%, 10\%, 30\%, 50\%, and 70\% of the mTagBFP2–mKate2 fitness landscape. Error bars indicate one standard deviation. Validation RMSE decreases substantially between 5\% and 10\% training data, followed by smaller, nonmonotonic changes at higher training fractions, indicating diminishing improvements in predictive performance as additional experimental observations become available.}
    \label{train_frac}
\end{figure}
Each configuration was evaluated across three random seeds, and prediction errors are reported as mean ± standard deviation. The model exhibited a substantial improvement in predictive performance when the training fraction increased from 5\% to 10\%. Mean validation RMSE decreased from \(0.1649\pm0.0288\) to \(0.0770\pm0.0046\), corresponding to a reduction of approximately 53.3\%. The reduction in variability across runs also indicates more consistent predictive performance at the larger training fraction.

Further increases in training-data availability produced comparatively smaller improvements. At 30\% training, the mean validation RMSE reached \(0.0677\pm0.0029\), while the 50\% and 70\% configurations achieved \(0.0700\pm0.0079\) and \(0.0657\pm0.0040\), respectively. Thus, validation performance did not improve monotonically with the number of training observations, although the lowest mean error was obtained using 70\% of the landscape. These results demonstrate that the pairwise phase-walk QEM can learn a predictive representation of the experimental landscape using substantially fewer observations than the complete genotype space. The pronounced improvement between 5\% and 10\% training, followed by diminishing reductions in validation error, suggests that both training-data availability and variational optimization influence predictive generalization.

\subsection{Effects of Layerwise Learning}

We next investigate the influence of the optimization strategy on its trainability. We compare direct full-circuit optimization with progressive layerwise optimization using the same phase-walk ansatz and COBYLA optimizer. In the direct approach, circuits with depths ranging from \(L=1\text{ to }15\) are independently initialized and optimized. In contrast, the progressive approach sequentially extends the circuit by introducing an additional walk parameter, followed by joint refinement of all active parameters. For progressive layerwise optimization, a maximum of 1,500 objective-function evaluations is allocated to each optimization stage. For direct optimization, the evaluation allowance starts at 1,500 for $L=1$ and increases by 1,520 for each additional layer, reaching 22,780 at $L=15$. Actual computational effort may differ due to optimizer termination criteria and the different circuit depths encountered during progressive optimization.

\begin{figure}
    \centering
    \subfloat[]{
    \includegraphics[width=0.49\linewidth]{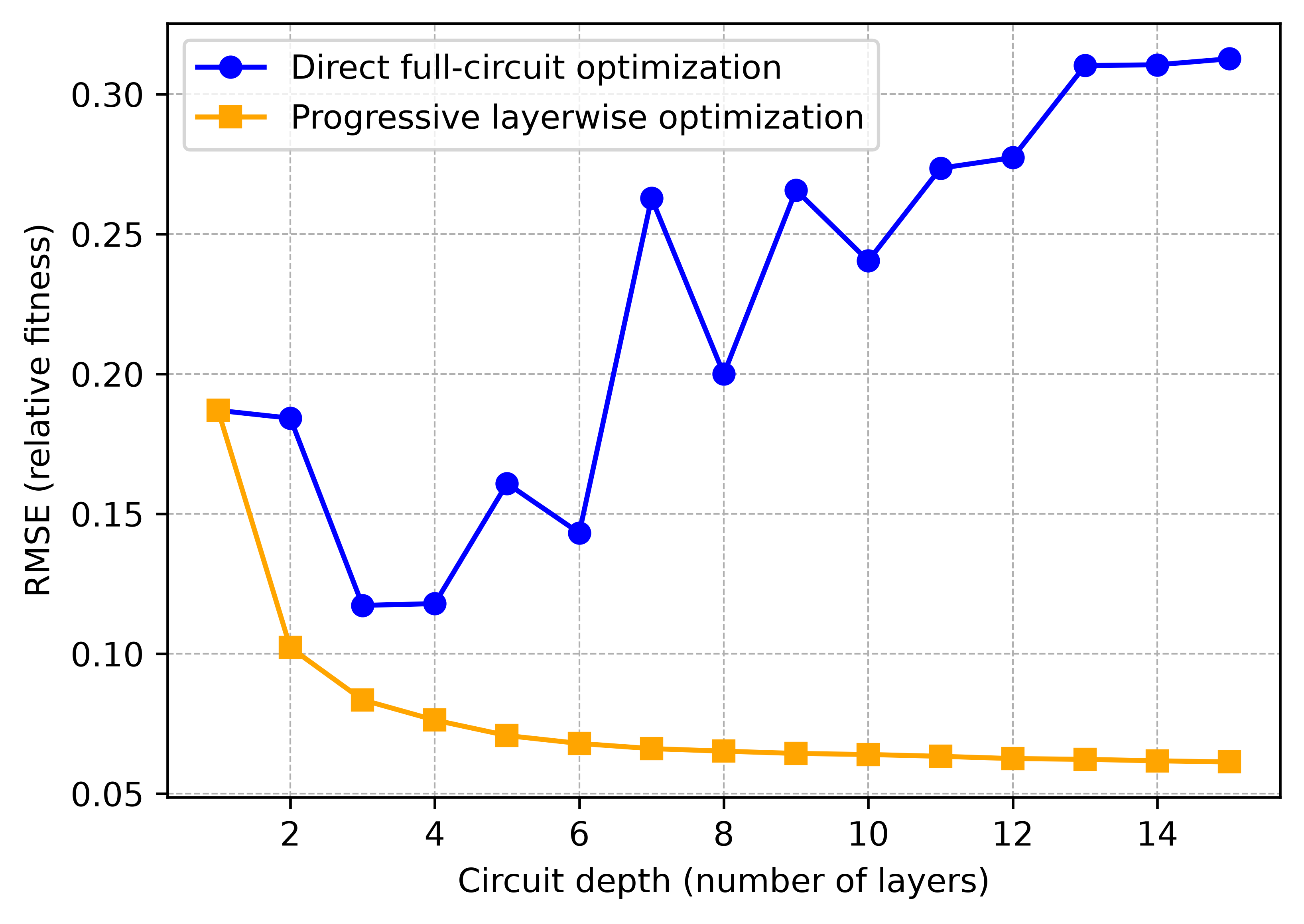}}
    \hfill
    \subfloat[]{\includegraphics[width=0.49\linewidth]{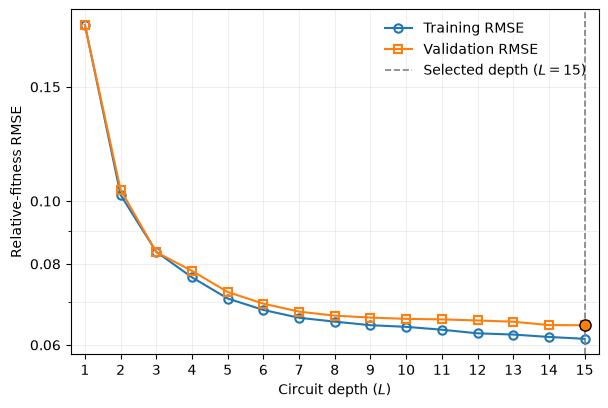}}
    \caption{Optimization behaviour of QEM on the mTagBFP2–mKate2 fitness landscape. (a) Training RMSE as a function of circuit depth for independently initialized direct optimization and progressive layerwise optimization. (b) Depth-wise training and validation RMSE under progressive layerwise optimization, displayed on a logarithmic scale. The vertical dashed line indicates the circuit depth selected by minimizing the validation RMSE across all investigated depths.}
    \label{opt_comp}
\end{figure}

Fig.~\ref{opt_comp}(a) presents the training root mean squared error (RMSE) as a function of circuit depth for both optimization strategies. At \(L=1\), both approaches achieve approximately the same training RMSE of \(0.187\). However, their optimization behaviour diverges as the circuit depth increases. Direct optimization initially reduces the training error, reaching an RMSE of approximately \(0.117\) at \(L=3\), but subsequently exhibits substantial fluctuations and an overall deterioration in performance at greater depths. At \(L=15\), the training RMSE increases to approximately \(0.313\). In contrast, progressive layerwise optimization consistently reduces the training error as additional layers are introduced, reaching an RMSE of approximately \(0.061\) at \(L=15\). At the maximum investigated depth, the progressive approach achieves approximately 26-fold lower training MSE than direct optimization.

To further examine the behaviour of progressive layerwise optimization, Fig.~\ref{opt_comp}(b) presents the training and validation RMSE across the investigated circuit depths on a logarithmic scale. The non-increasing training error is consistent with the probability-preserving initialization and acceptance procedure established in Sec.~\ref{LWL}. However, a reduction in training error does not necessarily imply improved generalization. Consequently, the final circuit depth is selected by minimizing the validation error over all investigated depths, according to Eq.~(\ref{model_sel}), rather than solely considering the deepest circuit or the lowest training error.

The deterioration of direct optimization at larger depths cannot be attributed to a reduction in the representational capacity of QEM. As established in Sec.~\ref{LWL}, the probability-preserving circuit extension ensures that the minimum achievable training loss cannot increase with circuit depth. The observed deterioration therefore reflects the inability of direct optimization to identify favourable parameter configurations under the investigated initialization and evaluation budgets. Progressive optimization mitigates this difficulty by initializing each extended circuit from a previously optimized solution.

These results demonstrate that the optimization strategy plays an important role in the effective training of the QEM architecture. Progressive layerwise optimization exploits previously learned parameters to initialize deeper circuits, enabling continued reductions in training error, whereas independently initialized direct optimization becomes less effective at larger depths under the investigated computational budgets. The present findings support progressive layerwise optimization as a practical approach for training deeper phase-walk quantum models.

\subsection{Comparison with Classical Epistatic Models}
Classical Walsh regression is selected as the primary benchmark because it provides an established mathematical framework for representing and reconstructing epistatic fitness landscapes. We consider ordinary least squares and LASSO regression across multiple interaction orders to investigate how predictive accuracy changes with the explicit inclusion and selection of higher-order Walsh features. These comparisons are intended to characterize the representational capabilities of QEM relative to conventional epistatic expansions, rather than to establish superiority over the broader class of nonlinear classical prediction methods. In classical epistatic regression, the fitness function is expressed as a linear combination of Walsh basis functions~\cite{Poelwijk2016},
\begin{equation}
    \hat{g}_{r_\mathrm{max}}(\mathbf{x})=\sum_{\substack{S\subseteq\{0,\ldots,k-1\}\\|S|\leq r_\mathrm{max}}}\beta_S\chi_S(\mathbf{x}),
\end{equation}
where \(\chi_S(x)=(-1)^{\sum_{i\in S}x_i}\), \(\beta_S\) denotes the regression coefficient associated with interaction \(S\), and \(r_\mathrm{max}\) determines the maximum interaction order. A pairwise model \((r_\mathrm{max}=2)\) includes only single-site and pairwise contributions and therefore cannot represent higher-order Walsh components of the fitness landscape. We additionally consider MoCHI \cite{Faure2024a} as a nonlinear classical benchmark. MoCHI models the phenotype through a learned nonlinear transformation of a latent trait constructed from explicit mutational interactions. We consider interaction orders $r_{\max}=1,2,3$, using a 20-unit sum-of-sigmoids transformation. Models are trained using Adam with a learning rate of 0.01 and a maximum of 500 epochs, with model selection based on validation MSE.

In contrast, QEM introduces first- and second-order interactions through a parameterized phase Hamiltonian but does not impose an equivalent restriction on its final fitness representation. The alternating application of diagonal phase evolution and quantum-walk dynamics generates interference between genotype amplitudes, producing a nonlinear computational-basis probability distribution. Consequently, higher-order dependencies can emerge in the predicted fitness landscape even when the phase Hamiltonian contains only pairwise interactions.
\begin{table}[h]
    \centering
    
\begin{tabular}{lrrrrr}
\toprule
Model & $r_{\max}$ & \#Param. & Training $R^2$
& Validation $R^2$ & Test $R^2$ \\
\midrule
Walsh OLS & 2 & 92   & 0.8735 & 0.8624 & 0.8857 \\
LASSO     & 2 & 62   & 0.8729 & 0.8634 & 0.8860 \\
Walsh OLS & 3 & 378  & 0.9394 & 0.9259 & 0.9278 \\
LASSO     & 3 & 222  & 0.9376 & 0.9283 & 0.9316 \\
Walsh OLS & 4 & 1093 & 0.9755 & 0.9619 & 0.9583 \\
LASSO     & 4 & 543  & 0.9727 & 0.9662 & 0.9620 \\
\midrule
MoCHI & 1 & 77  & 0.8357 & 0.8293 & 0.8567 \\
MoCHI & 2 & 155 & 0.9522 & 0.9473 & 0.9504 \\
MoCHI & 3 & 441 & 0.9806 & 0.9750 & 0.9704 \\
\midrule
QEM       & 2 & 106  & 0.9412 & 0.9342 & 0.9384 \\
\bottomrule
\end{tabular}

    \caption{\small Predictive performance of QEM and classical epistasis models on the mTagBFP2–mKate2 fitness landscape. Training, validation, and test coefficients of determination \(R^2\) are reported for ordinary least squares (OLS) and LASSO regression with Walsh interaction orders \(r_\mathrm{max}=2,3,4\), alongside QEM with a pairwise phase Hamiltonian \(r_\mathrm{max}=2\) and circuit depth \(L=15\). The parameter column reports the total number of fitted
    coefficients, including the intercept, for OLS; the number of nonzero feature coefficients, excluding the separately fitted intercept, for LASSO. For MoCHI, the parameter count includes both the latent-trait coefficients and the parameters of the nonlinear transformation, and the number of trainable variational parameters for QEM. QEM achieves predictive accuracy comparable to third-order Walsh regression despite explicitly parameterizing only single-site and pairwise phase interactions.}
    \label{tab:C-comp}
\end{table}
\begin{figure}[h]
    \centering
    \subfloat[Walsh OLS with $r_{\max}=2$]{\includegraphics[width=0.5\linewidth]{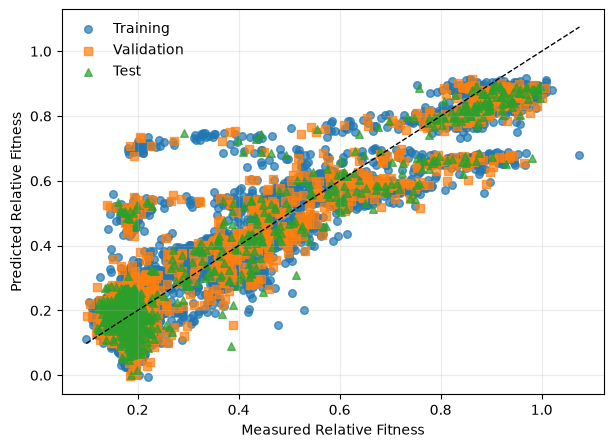}}
    \hfill
    \subfloat[QEM with $r_{\max}=2$]{\includegraphics[width=0.5\linewidth]{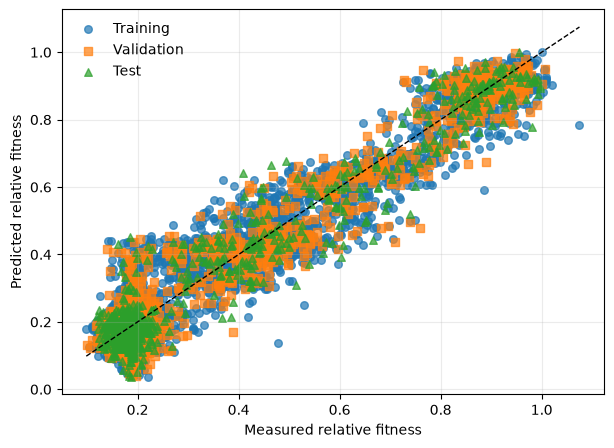}}
    \caption{Comparison of predicted and experimentally measured relative fitness for classical pairwise Walsh regression and QEM on the mTagBFP2–mKate2 landscape. (a) Ordinary least-squares regression using Walsh features up to second order \((r_\mathrm{max}=2)\). (b) Quantum Epistasis Model with pairwise phase interactions \((r_\mathrm{max}=2)\) and circuit depth \(L=15\). The dashed diagonal represents perfect agreement between predictions and experimental measurements. QEM predictions show closer overall agreement with the measured fitness values, consistent with the higher test coefficient of determination \((R^2=0.9384)\) compared to pairwise Walsh regression \((R^2=0.8857)\).}
    \label{fig:placeholder}
\end{figure}
All models are evaluated on the same training, validation, and test partitions described in Sec.~\ref{Setup}, using 70\% of the genotype space for training. The reported QEM configuration uses, \(r_\mathrm{max}=2\), and \(L=15\). For LASSO regression, the regularization parameter \(\alpha\) is selected by maximizing validation $R^2$ over 1,000 logarithmically spaced values between $10^{-4}$ and $10^{4}$. The test set is reserved exclusively for final performance evaluation.

As shown in Table \ref{tab:C-comp}, the pairwise Walsh models achieve test \(R^2\) values of 0.8857 and 0.8860 for OLS and LASSO regression, respectively. In comparison, QEM achieves a test \(R^2\) of 0.9384 using 106 variational parameters, comprising 91 shared phase coefficients and 15 independently trainable walk times. Notably, QEM also achieves slightly higher predictive accuracy than the third-order Walsh models, for which OLS and LASSO yield test \(R^2\) values of 0.9278 and 0.9316, respectively. These results suggest that the alternating phase-walk representation provides additional expressive flexibility beyond a conventional pairwise Walsh expansion.

Classical Walsh regression can accommodate higher-order epistatic dependencies by explicitly extending the interaction basis. However, the number of candidate features grows combinatorially with the maximum interaction order, as shown in Eq.~(\ref{eq:interaction_count}). For the 13-position mTagBFP2–mKate2 landscape, the corresponding feature space contains 92, 378, and 1,093 terms for interaction orders \(r_\mathrm{max}=2,3,4\), respectively. Although LASSO regularization can reduce the number of nonzero coefficients, the candidate interaction dictionary must still be considered during model construction and selection. In contrast, QEM retains a pairwise phase Hamiltonian while generating a nonlinear fitness representation through successive quantum phase and walk evolutions. The number of explicit variational parameters therefore remains \(91+L\), without introducing an independent parameter for each higher-order Walsh interaction.

The nonlinear classical benchmark, MoCHI, achieves test $R^2$ values of 0.8567, 0.9504, and 0.9704 for $r_{\max}=1,2,3$, respectively. The pairwise MoCHI model achieves higher predictive accuracy than QEM, although QEM uses approximately 31.6\% fewer trainable parameters. These results highlight the ability of both classical and quantum nonlinear representations to capture higher-order fitness dependencies without explicitly parameterizing higher-order interactions. QEM therefore provides an alternative compact representation rather than a demonstrated predictive or computational advantage.

\subsection{Higher-Order Interaction Structure in QEM Predictions}\label{spec_anal}

To further investigate the representational capabilities of QEM, we analyze the Walsh spectral structure of its predicted fitness landscape. Although the phase Hamiltonian is restricted to single-site and pairwise interactions (\(r_\mathrm{max}=2\)), the resulting computational-basis probability distribution is not subject to the same interaction-order restriction. For a relative-fitness landscape \(h(\mathbf{x})\), representing either the experimental landscape \(g(\mathbf{x})\) or the QEM prediction \(\hat{g}_{\boldsymbol{\Theta}}(\mathbf{x})\), the orthonormal Walsh coefficient is defined as
\begin{equation}
\omega_S=\frac{1}{\sqrt{2^k}}\sum_{\mathbf{x}\in\{0,1\}^k}h(\mathbf{x})\chi_S(\mathbf{x}).
\end{equation}
The spectral energy associated with interaction order $r$ is
\begin{equation}
E_r=\sum_{\substack{S\subseteq\{0,\ldots,k-1\}\\|S|=r}}|\omega_S|^2.
\end{equation}
To quantify the contribution of interactions beyond second order, we define the relative higher-order spectral energy as
\begin{equation}
\eta_{>2}=\frac{\sum_{r=3}^{k}E_r}{\sum_{r=1}^{k}E_r}.
\end{equation}

The zeroth-order contribution is excluded because it represents the constant component of the fitness landscape. The higher-order components account for approximately 6.39\% of the nonconstant spectral energy in the QEM-predicted landscape, compared with 12.67\% in the experimental landscape. Here, the experimental fitness landscape refers to the complete set of experimentally measured brightness values reported in~\cite{Poelwijk2019}, normalized with respect to the reference genotype.

\begin{figure}[h]
    \centering
    \includegraphics[width=0.65\linewidth]{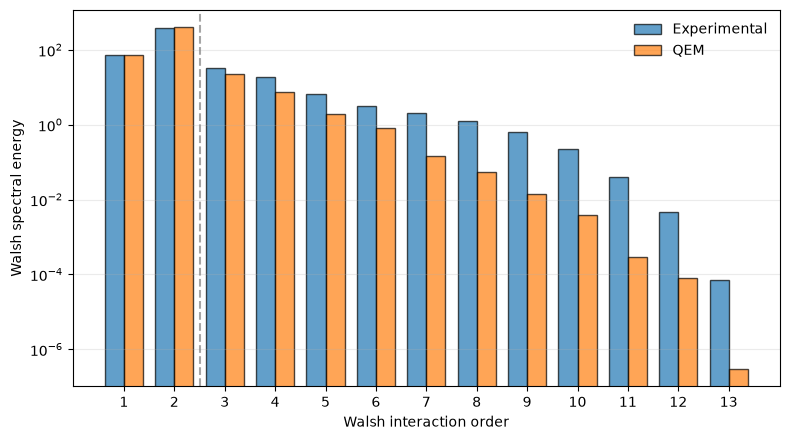}
    \caption{Walsh spectral energy distributions of the experimental and QEM-predicted fitness landscapes. The experimental spectrum is obtained from the complete set of 8,192 experimentally measured relative-fitness values. Although the QEM phase Hamiltonian contains only single-site and pairwise interactions ($r_{\max}=2$), the predicted landscape exhibits nonzero contributions at higher Walsh orders. Interactions of order $r\geq3$ account for approximately 6.39\% of the nonconstant spectral energy in QEM predictions, compared with 12.67\% in the experimental landscape.}
    \label{fig:W_Spec}
\end{figure}

To determine whether these higher-order components contribute to predictive performance, we reconstruct the QEM landscape after setting all Walsh coefficients of order greater than two to zero. The resulting second-order projection is then evaluated on the original test set. The complete QEM achieves a test RMSE of 0.0648 and \(R^2=0.9384\), whereas its second-order Walsh projection yields an RMSE of 0.0930 and \(R^2=0.8728\). Removing the higher-order components therefore increases the test RMSE by approximately 43.7\%. These findings demonstrate that the higher-order Walsh components generated by the QEM phase-walk evolution contribute substantially to its predictive accuracy. Notably, these components emerge without introducing independently trainable higher-order phase coefficients. The results therefore provide direct evidence that the representational capacity of QEM extends beyond the interaction order explicitly included in its phase Hamiltonian. Nevertheless, the reduced higher-order spectral energy relative to the experimental landscape indicates that QEM does not fully reconstruct the observed higher-order structure.

\section{Discussion}
The results demonstrate that the Quantum Epistasis Model (QEM) provides a structured variational quantum representation for learning protein fitness landscapes from incomplete experimental measurements. By combining a parameterized epistatic phase Hamiltonian with quantum-walk evolution, QEM generates a nonlinear probability distribution over the genotype space that can be mapped to relative fitness. The findings highlight the emergence of higher-order predictive dependencies from pairwise phase interactions, the effectiveness of progressive layerwise optimization, and the potential use of the learned quantum state for sampling and observable estimation.
\subsection{Representational Capabilities of the Phase-Walk Model}
Spectral decompositions have also been employed
to investigate the representational capabilities
and limitations of quantum learning models~\cite{Xiong2025}. A central feature of QEM is the distinction between the interaction order explicitly included in its phase Hamiltonian and the interaction structure of the resulting fitness representation. Although the Hamiltonian contains only single-site and pairwise Pauli-\(Z\) interactions, alternating phase and quantum-walk evolution generates interference between genotype amplitudes, producing a probability distribution that can contain higher-order dependencies. The classical comparison illustrates this distinction. With 106 variational parameters, QEM achieves a test \(R^2\) of 0.9384, compared with 0.8857 and 0.8860 for pairwise Walsh OLS and LASSO regression, respectively. Its accuracy is comparable to third-order Walsh regression despite explicitly parameterizing only pairwise phase interactions. The spectral analysis further demonstrates that higher-order components account for approximately 6.39\% of QEM's nonconstant Walsh energy. Removing these components increases test RMSE from 0.0648 to 0.0930, confirming their contribution to predictive accuracy. The analysis in Appendix A further clarifies the role of pairwise phase interactions in QEM. Restricting the phase Hamiltonian to single-site interactions yields a factorized probability distribution whose higher-order Walsh coefficients are entirely determined by the single-site polarizations. Introducing pairwise phase interactions removes this general factorization restriction and permits non-factorizable fitness representations. Consistent with this distinction, the first-order QEM achieves a test \(R^2\) of 0.270, compared with 0.9384 for the pairwise model under the same experimental partition.

These results indicate that QEM can generate useful higher-order predictive dependencies without introducing independent parameters for every higher-order Walsh interaction. Classical Walsh regression can also represent such effects by extending its interaction basis, although the candidate feature space grows combinatorially with interaction order. Since fourth-order classical regression achieves higher accuracy than QEM, the present findings establish an alternative parameterization rather than a predictive or computational advantage. Furthermore, the QEM phase coefficients should not be identified directly with biological epistatic coefficients, as the predicted fitness emerges from the complete phase-walk evolution.

The comparison with MoCHI further demonstrates that higher-order fitness dependencies can emerge from nonlinear classical representations. While pairwise MoCHI achieves higher predictive accuracy, QEM constructs its fitness representation through quantum interference rather than an explicitly parameterized nonlinear transformation. The present findings therefore establish QEM as an alternative mechanism for representing higher-order fitness dependencies, with a direct connection between the learned Walsh coefficients and quantum observables. The relative performance of quantum and classical epistasis models remains dependent on the target function and the benchmarking methodology \cite{deLima2026}.

\subsection{Learning from Incomplete Measurements and Optimization}
Learning fitness landscapes from incomplete measurements is particularly relevant because exhaustive experimental characterization becomes increasingly difficult as the number of mutation positions grows. QEM achieves meaningful predictive performance using limited training observations, with mean validation RMSE decreasing from 0.1649 to 0.0770 when the training fraction increases from 5\% to 10\%. Further increases in training-data availability yield comparatively smaller improvements. The optimization experiments additionally demonstrate the importance of progressive circuit construction. Direct optimization becomes less successful at greater circuit depths, whereas layerwise optimization reduces training RMSE to approximately 0.061 at \(L=15\), compared to 0.313 under direct optimization. This behaviour is supported by the probability-preserving initialization of additional layers, allowing previously optimized solutions to serve as starting points for deeper circuits. Although the non-increasing accepted training loss follows from the layerwise acceptance mechanism, the lower errors relative to direct optimization are empirical findings. These results support progressive learning as a practical training strategy for QEM, without establishing the absence of barren plateaus or guaranteeing improved performance for larger systems.

\subsection{Quantum Hardware Considerations and Future Directions}
The present investigation employs exact state vector simulation, providing direct access to the computational-basis probabilities required for fitness prediction. Although QEM admits a quantum-circuit implementation through single-qubit rotations and entangling gates, its practical realization on quantum hardware introduces challenges associated with circuit depth, gate errors, and measurement statistics. For the investigated 13-qubit model with pairwise phase interactions and \(L=15\) layers, the elementary decomposition requires approximately 2,340 CNOT gates before circuit optimization and hardware-specific compilation. The resulting circuit depth and connectivity requirements present substantial challenges for execution on noisy intermediate-scale quantum (NISQ) devices. Under independent computational-basis sampling, estimating the reference probability \(p_{\mathrm{ref}}= p_{\boldsymbol{\Theta}}(\mathbf{x}_{\mathrm{ref}})\) with relative standard error $\epsilon$ requires \(O(1/(p_{\mathrm{ref}}\epsilon^2))\) measurements when $p_{\mathrm{ref}}$ is small. If the reference probability scales as \(p_{\mathrm{ref}}=\Theta(2^{-k})\), the corresponding measurement requirement scales as \(O(2^k/\epsilon^2)\). Repeated probability estimation during variational optimization may therefore impose substantial measurement overhead.

Nevertheless, the learned quantum state also permits direct measurement of properties of the predicted fitness landscape without reconstructing its complete probability distribution. In particular, the Walsh coefficients of QEM-predicted relative fitness are related to expectation values of Pauli-\(Z\) operators. For a subset of mutation positions \(S\), the normalized Walsh coefficient satisfies
\begin{equation}
    \hat{\omega}_S=\frac{1}{2^k}\sum_x \frac{\langle P_\mathbf{x}\rangle}{\langle P_{\mathbf{x}_\mathrm{ref}}\rangle}\chi_S(x)\quad\implies\quad \frac{\hat{\omega}_S}{\hat{\omega}_\varnothing}=\bra{\psi_{\boldsymbol{\Theta}}}Z_S\ket{\psi_{\boldsymbol{\Theta}}}
\end{equation}
where \(Z_S=\prod_{i\in S}Z_i\) and \(\chi_S(x)\) denotes the corresponding Walsh character and \(\hat{\omega}_\varnothing=\frac{1}{2^k\langle P_{\mathbf{x}_\mathrm{ref}}\rangle}\) is the zeroth order walsh coefficient. This identity establishes a direct measurement-based characterization of the interaction structure of the QEM-predicted landscape. The expectation values can be estimated from computational-basis measurement outcomes without individually reconstructing genotype probabilities or estimating the small reference probability. These observables characterize the learned representation rather than independently determining the biological epistatic coefficients of the experimental landscape.

Future fault-tolerant quantum processors could enable more reliable execution of deeper QEM circuits and support coherent probability-estimation techniques for selected genotypes. However, fault tolerance alone does not resolve the computational costs of variational training, measurement, or reconstructing exponentially large fitness landscapes. The present results therefore establish the representational and learning capabilities of QEM under state vector simulation, while scalable hardware implementation and potential computational benefits over classical methods remain subjects for further investigation.

\section{Conclusion}
We have introduced Quantum Epistasis Model (QEM), a supervised variational quantum framework for predicting protein fitness landscapes through alternating epistatic phase interactions and quantum-walk dynamics. Evaluated on the 13-position mTagBFP2–mKate2 landscape, QEM achieved a test \(R^2\) of 0.9384 using 106 variational parameters, outperforming pairwise Walsh regression and achieving predictive accuracy comparable to third-order Walsh models. Comparison with nonlinear MoCHI regression further highlights the trade-off between predictive accuracy and model parameterization. Progressive layerwise optimization substantially improved training performance relative to direct circuit optimization in the investigated comparison. Walsh spectral analysis further demonstrated that the learned fitness representation contains higher-order components despite the phase Hamiltonian being restricted to single-site and pairwise interactions. Removing these components increased test RMSE by 43.7\%, establishing their contribution to predictive accuracy. These findings demonstrate the potential of structured quantum phase-walk models as alternative representations of epistatic fitness landscapes. While the present results establish predictive and representational capabilities under exact statevector simulation, practical hardware implementation, scalable training, and potential computational advantages remain open challenges.
\subsection*{Acknowledgment}
MD would like to acknowledge Prof. Miloud Bessafi for his encouraging comments on the work presented.

\subsection*{Code and Data Availability}
The Code and Dataset used for the experiments presented in this study are available at \url{https://github.com/daud-19/Quantum-Epistasis-Model.git}.

\subsection*{Funding Disclosure}
MD is supported by a PhD grant from the Region Reunion and European Union (FEDER-FSE 2021/2027) 2023062, 345879, also by UWA Scholarship for International Research Fee (SIRF). PEACCEL was supported through a research program partially co-funded by the European Union (UE) and Region Reunion (FEDER).
\subsection*{Conflict of Interest}
Author FC is linked to the company PEACCEL.

\begin{appendices}
\section{Effect of Phase Interaction Order}\label{apx1}
We examine the representational restrictions imposed by limiting the epistatic phase Hamiltonian to single-site interactions \((r_\mathrm{max}=1)\). Under this restriction, the phase and walk Hamiltonians are:
\begin{equation}
    H_{\mathrm{epi}}^{(1)}(\boldsymbol{\theta})=\sum_{i=0}^{k-1}\theta_iZ_i,\qquad H_W=\sum_{i=0}^{k-1}X_i.
\end{equation}
Since operators acting on different qubits commute, the corresponding phase-walk layer factorizes into single-qubit operations:
\begin{equation}
U_\ell(\boldsymbol{\Theta})=U_\mathrm{walk}(t_\ell)U_\mathrm{phase}(\boldsymbol{\theta})=\bigotimes_{i=0}^{k-1}\left(e^{-it_\ell X_i}e^{-i\theta_iZ_i}\right),
\end{equation}
where each factor acts on its corresponding qubit. The initial QEM state is also separable, \(\ket{\Psi_{\mathrm{init}}}
=\ket{+}^{\otimes k}\). Hence, for any circuit depth \(L\), the final state necessarily takes the product form
\begin{equation}
    \ket{\Psi_\mathrm{final}}=\bigotimes_{i=0}^{k-1}\ket{\psi_i(\boldsymbol{\Theta})}\qquad\text{with}\qquad\ket{\psi_i(\boldsymbol{\Theta})}=\left[
\prod_{\ell=1}^{L}
e^{-it_\ell X_i}e^{-i\theta_iZ_i}
\right]|+\rangle.
\end{equation}

The computational-basis measurement probability for any genotype \(\mathbf{x}\) factorizes to \(p_{\boldsymbol{\Theta}}(\mathbf{x})=\prod_{i=0}^{k-1}p_i(x_i)
\), where \(p_i(x_i)=|\braket{x_i}{\psi_i(\boldsymbol{\Theta})}|^2\). This factorization is independent of circuit depth. Increasing the number of phase-walk layers cannot introduce statistical dependencies between mutation positions when the phase Hamiltonian contains only single-site interactions. For \(L=1\), the single-qubit probabilities satisfy
\begin{equation}
    p_i(0)=\frac{1+\sin(2t)\sin(2\theta_i)}{2}, \qquad p_i(1)=1-p_i(0).
\end{equation}
For unrestricted parameters, choosing \(t=\pi/4\) allows the independently adjustable \(\theta_i\) to realize any Bernoulli marginal distribution. Thus, one layer already spans the family of factorized probability distributions, although additional layers may still affect optimization.

Using the prediction rule defined in Eq.~(\ref{readout}),
the $r_\mathrm{max}=1$ model yields
\begin{equation}
\hat{g}_{\boldsymbol{\Theta}}^{(1)}(\mathbf{x})
=
\prod_{i=0}^{k-1}
\frac{p_i(x_i)}{p_i(x_{\mathrm{ref},i})},
\end{equation}
which establishes that the first-order QEM represents a
multiplicative relative-fitness model. Consequently,
the predicted relative-fitness values satisfy
multiplicative factorization constraints across
mutation positions. In particular, for any distinct
positions $i$ and $j$,
\begin{equation}
\hat{g}_{\boldsymbol{\Theta}}^{(1)}(\mathbf{x})
\hat{g}_{\boldsymbol{\Theta}}^{(1)}(\mathbf{x}^{(ij)})
=
\hat{g}_{\boldsymbol{\Theta}}^{(1)}(\mathbf{x}^{(i)})
\hat{g}_{\boldsymbol{\Theta}}^{(1)}(\mathbf{x}^{(j)}),
\end{equation}
where $\mathbf{x}^{(i)}$ and $\mathbf{x}^{(ij)}$ denote
genotypes obtained by flipping position $i$ and both
positions $i$ and $j$, respectively.

Therefore, the predicted effects of combinations of
mutations are constrained by the individual
position-dependent factors. This restriction does not
imply that higher-order Walsh coefficients vanish,
since a multiplicative fitness representation can
contain nonzero higher-order components when
expressed in the Walsh basis.

To demonstrate this, we define the single-qubit
polarization $m_i=p_i(0)-p_i(1)$, such that
\begin{equation}
p_i(x_i)=\frac{1+m_i(-1)^{x_i}}{2}.
\end{equation}
Writing the Walsh characters as
$\chi_S(\mathbf{x})=(-1)^{\sum_{i\in S}x_i}$,
with $\chi_{\{i\}}(\mathbf{x})=(-1)^{x_i}$,
the predicted relative-fitness landscape becomes
\begin{equation}
\hat{g}_{\boldsymbol{\Theta}}^{(1)}(\mathbf{x})
=
\frac{
\prod_{i=0}^{k-1}
[1+m_i\chi_{\{i\}}(\mathbf{x})]
}{
\prod_{i=0}^{k-1}
[1+m_i\chi_{\{i\}}(\mathbf{x}_{\mathrm{ref}})]
}.
\end{equation}

Let
\begin{equation}
D=
\prod_{i=0}^{k-1}
[1+m_i\chi_{\{i\}}(\mathbf{x}_{\mathrm{ref}})].
\end{equation}
Expanding the numerator in the Walsh basis gives
\begin{equation}
\hat{g}_{\boldsymbol{\Theta}}^{(1)}(\mathbf{x})
=
\frac{1}{D}
\sum_{S\subseteq\{0,\ldots,k-1\}}
\left(\prod_{i\in S}m_i\right)
\chi_S(\mathbf{x}).
\end{equation}
Under the conventional Walsh coefficient normalization
\begin{equation}
    \hat{\omega}_S^{(1)}=2^{-k}\sum_{\mathbf{x}\in\{0,1\}^k}\hat{g}_{\boldsymbol{\Theta}}^{(1)}(\mathbf{x})\chi_S(\mathbf{x}).
\end{equation}
Walsh orthogonality gives
\begin{equation}
\hat{\omega}_S^{(1)}=\frac{1}{D}\prod_{i\in S}m_i,\qquad\hat{\omega}_{\varnothing}^{(1)}=\frac{1}{D}.
\end{equation}
Thus, the $r_\mathrm{max}=1$ model can exhibit nonzero Walsh
coefficients at arbitrary interaction orders.
However, these coefficients are not independent.
For any disjoint subsets $S$ and $T$,
\begin{equation}
\hat{\omega}_{S\cup T}^{(1)}\hat{\omega}_{\varnothing}^{(1)}=\hat{\omega}_S^{(1)}\hat{\omega}_T^{(1)},\qquad S\cap T=\varnothing.
\end{equation}
The higher-order coefficients are therefore
entirely determined by the single-site polarizations.
They do not represent independently adjustable
higher-order dependencies. The same factorization constraint holds under the orthonormal Walsh-Hadamard convention used in Sec.~\ref{spec_anal}, since changing the normalization multiplies every Walsh coefficient by the same constant.

For \(r_\mathrm{max}=2\), the epistatic Hamiltonian additionally contains pairwise operators, shown in Eq.~(\ref{spin_hamiltonian}), these interactions can prevent the general phase-walk evolution from factorizing into independent single-qubit operations. This distinction can be demonstrated analytically using a two-qubit example. Consider the phase-walk circuit,
\begin{equation}
    U(t,\vartheta)=e^{-it(X_1+X_2)}e^{-i\vartheta Z_1Z_2}\quad\ket{\Psi}_\mathrm{Init}=\ket{++}.
\end{equation}
The resulting computational-basis probabilities are
\begin{align}
\nonumber p(00)=p(11)
&=\frac{1+\sin(4t)\sin(2\vartheta)}{4},\\
p(01)=p(10)
&=\frac{1-\sin(4t)\sin(2\vartheta)}{4}.
\end{align} 
The individual single-qubit polarizations vanish \(\langle Z_1\rangle=\langle Z_2\rangle=0\), while the connected two-qubit correlation is 
\begin{equation}
    C_{12}=\langle Z_1Z_2\rangle-\langle Z_1\rangle\langle Z_2\rangle=\sin(4t)\sin(2\vartheta)
\end{equation}
For example, choosing \(t=\pi/8\) and \(\vartheta=\pi/12\) yields \(C_{12}=1/2\), demonstrating a non-factorizable output distribution. In contrast, the \(r_\mathrm{max}=1\) circuit necessarily satisfies \(C_{ij}=0\) for every pair of distinct positions, because its output distribution factorizes. Therefore, introducing pairwise phase interactions expands the representable distribution family beyond the multiplicative fitness representations accessible to (\(r_\mathrm{max}=1\)). It does not, however, guarantee nonzero correlations for every parameter configuration.

We additionally evaluate the \(r_\mathrm{max}=1\) QEM on the mTagBFP2–mKate2 fitness landscape using the same training, validation and test partition as the principal \(r_\mathrm{max}=2\) experiment. Both configurations use random seed 42 for data partitioning and parameter initialization, progressive layerwise optimization, and maximum depth \(L=15\). Validation-based model selection identifies depth \(L=9\) for \(r_\mathrm{max}=1\), yielding a test RMSE of 0.223 and \(R^2=0.270\). The training and validation errors remain approximately constant over the investigated depths, consistent with the representational restriction established above. In comparison, the \(r_\mathrm{max}=2\) model achieves a test RMSE of 0.0648 and \(R^2=0.9384\) at depth \(L=15\). The substantial difference in predictive accuracy supports the importance of including pairwise phase interactions when modeling the investigated fitness landscape. The comparison does not isolate interaction order from the accompanying increase in trainable parameters, nor does it establish an advantage over classical nonlinear representations.

\end{appendices}

\bibliography{references}

\end{document}